\documentclass[journal]{IEEEtran}
\usepackage[T1]{fontenc}
\usepackage{amsmath,amssymb,mathptmx,helvet}
\usepackage{graphicx,booktabs,cite,url,balance}
\usepackage[hidelinks]{hyperref}
\usepackage{orcidlink}
\newcommand{\researcher}{Haoyue Yan\,\orcidlink{0000-0002-3079-0969}, \textit{Member, IEEE}}
\hypersetup{pdfauthor={Haoyue Yan},pdfinfo={ORCID={0000-0002-3079-0969},AuthorORCID={https://orcid.org/0000-0002-3079-0969}}}

\ifdefined\pdfsuppressptexinfo\pdfsuppressptexinfo=15\relax\fi
\ifdefined\pdfinfoomitdate\pdfinfoomitdate=1\relax\fi
\hypersetup{pdfsubject={Switching, settling and common-mode feedback in a 130-nm incremental converter},pdfkeywords={incremental ADC, two-capacitor SAR, auto-zero, switched capacitor, residue, common-mode feedback}}
\newcommand{\uV}{\ensuremath{\mu\mathrm{V}}}
\newcommand{\uW}{\ensuremath{\mu\mathrm{W}}}
\newcommand{\uA}{\ensuremath{\mu\mathrm{A}}}
\newcommand{\us}{\ensuremath{\mu\mathrm{s}}}
\newcommand{\um}{\ensuremath{\mu\mathrm{m}}}

\newcommand{\kohm}{\ensuremath{\mathrm{k}\Omega}}
\newcommand{\mohm}{\ensuremath{\mathrm{M}\Omega}}
\newcommand{\fig}[1]{Fig.~\ref{fig:#1}}
\newcommand{\tab}[1]{Table~\ref{tab:#1}}
\newcommand{\sgn}{\mathop{\rm sgn}\nolimits}

\makeatletter
\newcommand{\kindfig}{\def\@captype{figure}}
\newcommand{\kindtable}{\def\@captype{table}}
\makeatother
\newcommand{\smallfig}[3]{\begin{figure}[!t]
\centering#2
\caption{#3}\label{fig:#1}
\end{figure}}
\newcommand{\widefig}[4][1]{\begin{figure*}[!t]
\centering#3
\caption{#4}\label{fig:#2}
\end{figure*}}

\hypersetup{pdftitle={Residue-Handoff Transients and Common-Mode Sensing in a Two-Capacitor Extended-Counting Incremental ADC in 130-nm CMOS}}
\title{Residue-Handoff Transients and Common-Mode Sensing in a Two-Capacitor Extended-Counting Incremental ADC in 130-nm CMOS}
\author{\researcher}
\begin{document}
\maketitle
\begin{abstract}
In an incremental analog-to-digital converter with two-capacitor extended counting, the last coarse decision sets the polarity of a threshold shift at the first fine comparison. Transistor-level simulations of a 130-nm, \mbox{1.2-V} design trace this shift to charge retained at the comparator input. Extending auto-zero through the final reference transition reduced the fitted threshold magnitude from 581 to 31~microvolts. Across six matched transitions, the comparator input shifted by about 465~microvolts and the held residue by at most 0.204~microvolts. In 328 targeted dc pairs, disagreements between the first fine decision and the residue sign fell from 38 to 2. The two timings gave identical output codes in all 116 paired tone conversions with transient noise. In the shared amplifier, distributed capacitance destabilized the common-mode feedback loop when each sensing arm comprised 248 polysilicon sections. Shortening each arm to four sections and revising compensation restored stability at a cost of about 11~dB in differential gain. Minimum differential and common-mode phase margins at symmetric bias were 59.21 and 69.39~degrees, respectively. Converter tests with polysilicon resistors were limited to short noiseless transients.
\end{abstract}
\begin{IEEEkeywords}
Auto-zero, common-mode feedback, extended counting, incremental ADC, switched-capacitor circuits.
\end{IEEEkeywords}

\section{Introduction}
A first-order incremental analog-to-digital converter (ADC) represents the input average by a coarse count and the residual charge on the integrator~\cite{tan_incremental_2020}. Extended counting resolves this charge in a short binary search~\cite{zhang_multi-step_2016}. Kuo~\textit{et~al.}~\cite{kuo_multi-step_2021} shared one operational transconductance amplifier (OTA) between the integrator and a two-capacitor successive-approximation register (SAR) ADC. Their 180-nm prototype achieved a signal-to-noise-and-distortion ratio (SNDR) of 96.6~dB over 1.2~kHz at 33.2~\uW.

In this architecture the residue stays on the feedback capacitors as the OTA changes roles. The comparator, however, must disconnect its coarse input network before sensing the residue. Near the decision threshold, even a small charge left on the preamplifier gates can reverse the first SAR bit.

Interstage gain calibration rescales the residue~\cite{guo_946_2025}, and parasitic compensation can improve integrator linearity~\cite{li_az}. Here we derive the additive, decision-dependent offset at the comparator from the retained gate charge and show how the final auto-zero pulse can suppress it.

The OTA drives the common-mode feedback (CMFB) sensor in both phases. Long sensing arms limit differential loading, but their distributed capacitance delays feedback. We quantify the gain and bandwidth penalties of shortening the arms and retuning compensation to recover stability.

\section{Charge Transfer and Extended Counting}
\subsection{Coarse Integration}
The ADC in \fig{system} operates at 1.2~V with a common mode of 0.6~V and clock period $T=1/(642~\mathrm{kHz})$. Let $u_k$ and $x_k$ denote the sampled input and the integrator output after transfer in cycle $k$, both normalized to the reference span $R=V_{\rm RP}-V_{\rm RN}=0.6$~V.

\widefig{system}{\includegraphics[width=1\textwidth]{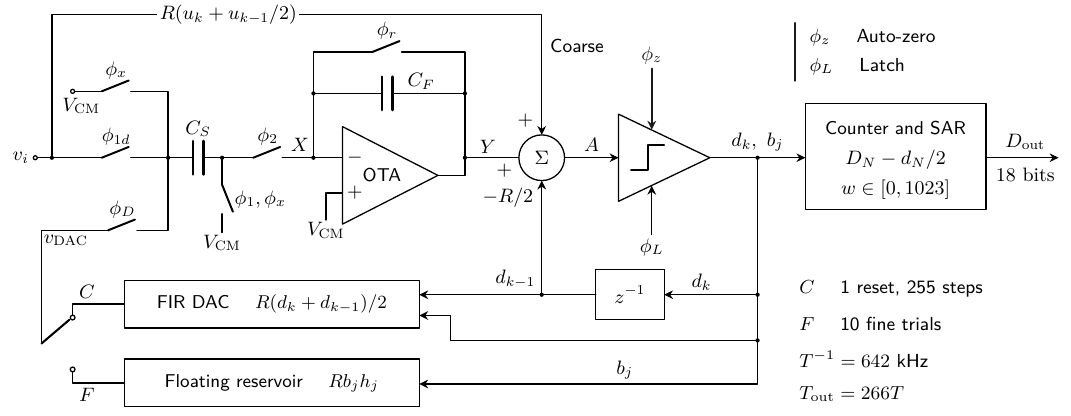}}{One leg of the differential ADC. The two halves of $C_S$ apply the present and previous decisions during integration (C) and share charge with the floating reservoir $C_R$ during fine conversion (F). Adder weights precede passive attenuation. The feedforward paths open before the first fine comparison. Commutators are omitted.}

Both halves of the sampling capacitor $C_S$ acquire the input with their top plates at common mode. The passive adder combines the previous output, present and delayed inputs, and preceding decision. Sampling the opposite leg gives the delayed input its positive sign. For ideal ratios and $x_0=u_0=d_0=0$, the decision $d_k\in\{-1,+1\}$ and state update follow from charge conservation,
\begin{align}
 d_k&=\sgn\!\left[x_{k-1}+u_k+(u_{k-1}-d_{k-1})/2\right],\label{eq:coarse}\\
 x_k&=x_{k-1}+u_k-(d_k+d_{k-1})/2 .\label{eq:update}
\end{align}
The two halves form a two-tap finite impulse response (FIR) digital-to-analog converter (DAC) with equal weights. Since the delayed tap starts at common mode, every decision except the last contributes twice. Summing (\ref{eq:update}) over $N=255$ cycles gives $D_N-d_N/2$ for the coarse count, with $D_N=\sum_{k=1}^N d_k$.

\subsection{Two-Capacitor SAR Readout}
Each leg has equal sampling and feedback capacitances $C_S=C_F=3.1992$~pF. While the OTA holds $Rx_N$ on $C_F$, the sampling capacitors discharge. In series, they present $C_S/2$ to the floating reservoir $C_R$ formed by two oppositely oriented 804.9-fF capacitors in parallel.

Let $Rh_j$ and $Rr_j$ denote reservoir voltage and residue after trial $j$, with $h_0=1$ and $r_0=x_N$. For decision $b_j=\sgn(r_{j-1})$, charge conservation gives
\begin{align}
 h_j&=\frac{C_R}{C_R+C_S/2}h_{j-1},&
 r_j&=r_{j-1}-b_j\frac{C_S}{C_F}h_j .\label{eq:share}
\end{align}
Each step uses the voltage \emph{after} sharing. Switch loading shifts the first division ratio from 0.5016 to an average of 0.4999 at 302~Hz in the compact ADC. A positive bit reduces the residue and adds to the binary estimate
\begin{equation}
 \widehat V=\frac{R}{N}\left(D_N-\frac{d_N}{2}+
               \sum_{j=1}^{10} b_j2^{-j}\right).\label{eq:code}
\end{equation}
Omitting the last half tap shifts the result by 256 codes. The 261\,120 ideal levels are spaced by $2R/(1024N)=4.596~\uV$.

\subsection{Decision History and OTA Bias}
Opposite decisions cancel the DAC charge but can increase the step $R|\Delta x_k|$, where $\Delta x_k=x_k-x_{k-1}$. Above half scale, the resulting $R|u_k|$ exceeds the step $R(1-|u_k|)$ for equal decisions aligned with the input.

A longer decision history constrains the input itself. For a sinusoid up to 1.2~kHz with peak amplitude at most $0.99R$, sampling at 642~kHz gives $|u_i-u_{i-1}|\le D_u=0.0117$ for \mbox{$2\le i\le N$}. For four alternating decisions ending at $k\ge6$, the ideal first-order loop satisfies
\[
 R|\Delta x_k|\le \frac{1+6.5D_u}{3}R < 0.36R .
\]
Supplementary Section~XIII-B derives this bound in (S53).

{\setlength{\baselineskip}{11.5pt}The benefit of bias gating depends on the OTA energy consumed while these steps settle. The intervals selected by four alternating decisions and the certified early-cycle patterns accounted for only \mbox{1.8--1.9\%} of signed net analog energy at fixed bias (supplementary Sections~XIV-C and XV-E). Any saving must also cover the control overhead. Fixed bias was retained because none of the pulsed-bias variants met all settling limits over the tested 120-transfer matrix at the reduced-energy target (supplementary Table~SXV).\par}\vspace{-.6\baselineskip}

\section{Common-Mode Sensing in the Shared OTA}
\subsection{Distributed Sensing Impedance}
The compact OTA in \fig{signal} uses an input pair with $W/L=2~\um/0.75~\um$ and three parallel output devices of each polarity per leg. With equal sensing resistors $R_C$ and negligible gate current, $V_s$ equals the mean output voltage at dc. If $V_s$ exceeds $V_{\rm CM}$, the sensing pair lowers $V_F$. The upper current sources then raise $G_P$ and $G_N$, reducing the pMOS output currents and restoring the common mode. Mismatch between the arms couples differential swing into $V_s$.

\widefig[.84]{signal}{\includegraphics[width=.84\textwidth]{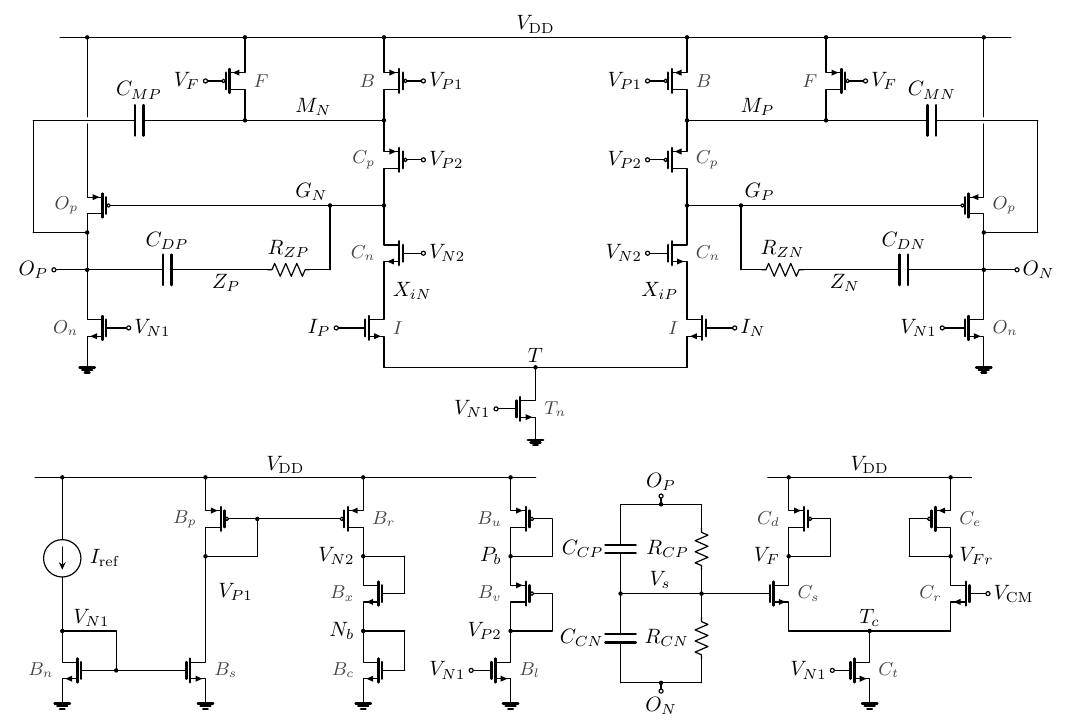}}{Shared OTA and continuous-time CMFB. Input $I_P$ drives $O_P$ through $G_N$. Capacitors $C_M$ return to the first-stage cascode nodes and the series $R_Z$--$C_D$ branches to the output transistor gates. Circuit sheets 1 and 5 detail the amplifier and resistor networks.}

Replacing each ideal 20-\mohm{} resistor with a distributed model of 248 polysilicon sections gives 19.98~\mohm{} per arm but introduces 1.60~pF to the substrate. Let $Y_{ij}(s)$ be the arm admittances at complex frequency $s$, with port 1 at the output, port 2 at $V_s$ and the substrate at ac ground. A capacitor $C_C$ bridges each arm. For common-mode drive $V_{\rm o,cm}$, current balance at the unloaded sense node gives
\begin{equation}
 \frac{V_s}{V_{\rm o,cm}}=\frac{sC_C-Y_{21}}{sC_C+Y_{22}} .\label{eq:cm}
\end{equation}
For an ideal resistor, $-Y_{21}=Y_{22}$ and the ratio is unity. Charging the distributed capacitance adds nearly $90^\circ$ of lag at 28.2~kHz, where the CMFB return ratio reaches $-180^\circ$ with 28.2~dB of excess gain (\fig{stability}). The unstable closed-loop poles explain the growing 59.05-kHz oscillation following a common-mode pulse (supplementary Fig.~S3).

\smallfig{stability}{\includegraphics[width=\columnwidth]{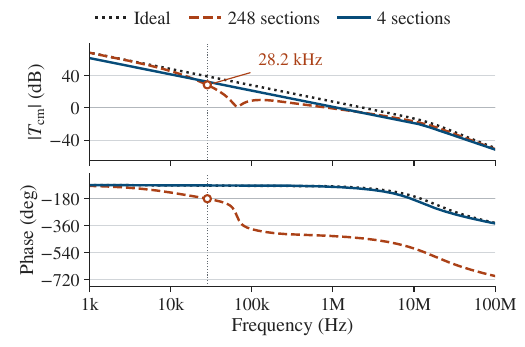}}{CMFB return ratio $T_{\rm cm}$ for $1+T_{\rm cm}=0$. Circles mark the first negative-real crossing for 248 sections. The load per output is 2~pF with ideal or long arms and 2.3~pF with retuned four-section arms.}

\smallfig{settling}{\includegraphics[width=\columnwidth]{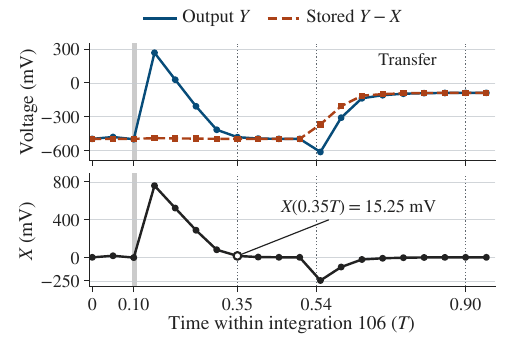}}{Retuned OTA during the second conversion of a 302-Hz tone at $0.707R$ peak. Shading marks commutation and dotted lines mark the pre-latch sample, transfer command and final sample. During reversal, the large excursions of the output $Y$ and summing node $X$ nearly cancel in the stored voltage $Y-X$ across $C_F$.}

\subsection{Stability and Differential Gain}
Four sections per arm reduce the resistance to 322~\kohm{} and substrate capacitance to 25.9~fF. To restore the loaded margins we increased $C_C$ from 60 to 160~fF, $C_M$ from 320 to 820~fF and $C_D$ from 290 to 500~fF. The 14.5-\kohm{} resistors $R_Z$ and the comparator loads also use polysilicon models.

With a 1-\uA{} bias reference at 1.2~V and $25\,^\circ$C, the retuned OTA dissipates 27.33~\uW{} at a common mode of 600.9~mV. At 2.3~pF per output the differential and common-mode phase margins are $82.4^\circ$ and $77.9^\circ$. Over 270 combinations of device and passive models, supply, temperature and load, their minima at symmetric bias are $59.21^\circ$ and $69.39^\circ$, respectively.

Under differential excitation the midpoint is a virtual ground. At 1~Hz the sensing conductance at each output rises from 0.05 to 3.10~$\mu$S. The remaining conductance stays near 1.16~$\mu$S, so the change in loading accounts for the gain reduction from 107.0 to 96.1~dB (supplementary Section~\mbox{IV-A}). With revised compensation the differential unity-gain frequency falls from 8.31 to 4.71~MHz.

\widefig{plates}{\includegraphics[width=1\textwidth]{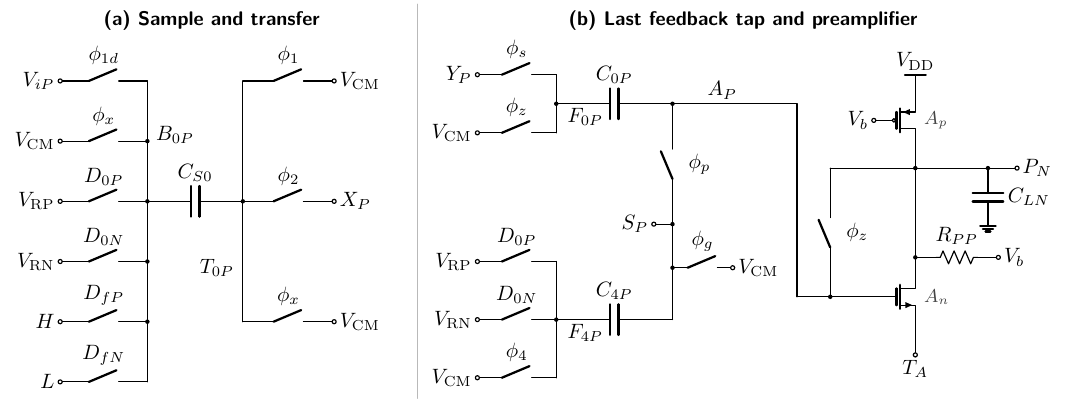}}{(a) One sampling half on the positive leg. The other half applies the delayed decision. (b) Final reference path and auto-zeroed preamplifier. Switch $\phi_p$ connects adder node $S_P$ to gate $A_P$. The direct and delayed input paths to $S_P$ are omitted. All switches shown are complementary transmission gates.}

\subsection{Settling During Polarity Reversal}
Every two integration cycles the input and output commutators reverse polarity. The resulting transient in differential output $Y$ can overstate the disturbance in the stored charge $C_F(Y-X)$ because the summing node $X$ moves in the same direction (\fig{settling}).

In \fig{plates}(a), $\phi_1$ samples the input and $\phi_2$ transfers charge. For a required step $s_k=R[u_k-(d_k+d_{k-1})/2]$, let $\Delta$ denote the change from $0.35T$ to $0.90T$. The output error $e_Y$ comprises the voltage error $e_F$ across $C_F$ and the motion of $X$,
\begin{equation}
 e_Y=\Delta Y-s_k=\underbrace{\Delta(Y-X)-s_k}_{e_F}+\Delta X .\label{eq:settle}
\end{equation}

For the largest transfer error in eight nominal noiseless conversions, $e_Y=-15.68$~mV but $e_F=-0.290$~mV. During the preceding hold $Y$ rose by 15.24~mV, leaving $-439~\uV$ of error between consecutive $0.90T$ samples. The intermediate sample cancels in this difference but still affects the comparison.

The differential gate voltage $a=A_P-A_N$ in \fig{plates}(b) can differ in sign from the external input. In 20 paired noiseless conversions, 15 of 5100 coarse decisions with polysilicon resistors disagreed with $\sgn[a(0.35T)]$, compared with two for ideal sensing. Fourteen of the 15 coincided with commutation. All fine decisions agreed with the sampled gate polarity.

The two designs differed by at most one code at 1.2 and 1.08~V (eight conversions each). With slow devices at 1.08~V and $125\,^\circ$C, the difference reached five codes in four conversions. The dc initialization leaves cold startup untested.

\section{Charge Retention at Residue Handoff}
\subsection{Origin of the Decision-Dependent Offset}
The preamplifier can present the wrong residue polarity to the latch even when the integrator has settled. At the last coarse transfer, $d_N$ selects the reference on $C_4$ in \fig{plates}(b). The reference switch opens while $\phi_p$ still connects the adder to the preamplifier. With auto-zero already off, opening $\phi_p$ leaves a decision-dependent charge on the input gates.

\widefig{handoff}{\includegraphics[width=1\textwidth]{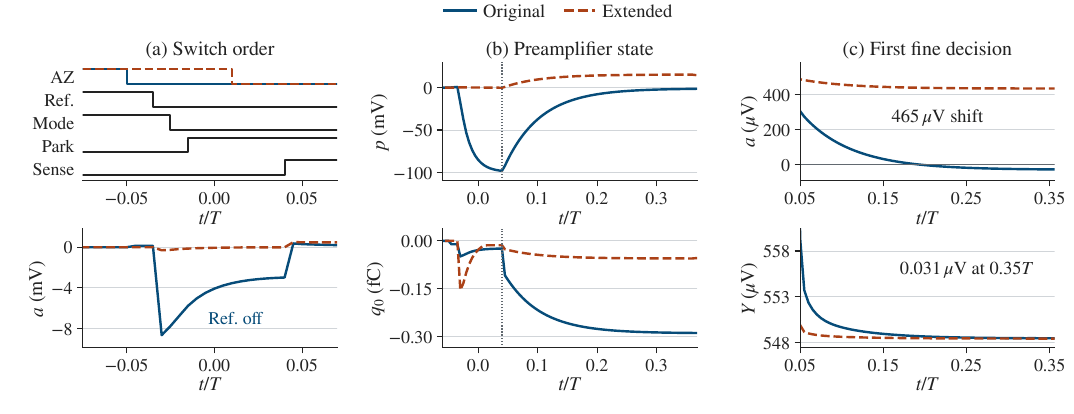}}{Handoff in the compact ADC with ideal sensing and $d_N=-1$. Time zero denotes entry into the fine phase. (a) Switch commands and gate voltage $a$. (b) Differential drain voltage $p$ and gate-side charge $q_0$ on $C_0$. (c) The gate voltages differ by about 465~\uV{} while the held residues nearly coincide.}

During auto-zero, $\phi_z$ connects $A_P$ to the opposite drain $P_N$ and clamps the driven plate of $C_0$ to common mode. Keeping this path closed after adder isolation lets the excess charge decay. Moving only the last auto-zero release from $0.950T$ to $1.010T$ relative to the start of the last integration leaves 46.7~ns of nonoverlap before $\phi_s$ connects $C_0$ to the held residue (supplementary Fig.~S1).

\subsection{Charge at the First Fine Comparison}
For the dc input near 300~mV in \fig{handoff}, both timings give identical coarse decisions and $d_N=-1$. The large excursion at the switched plate of $C_4$ alone overstates the change in capacitor charge. During the first 7.8~ns after reference release, the differential voltages at the switched and adder plates change by $-10.34$ and $-8.80$~mV, respectively. With extended auto-zero the corresponding changes are $-1.96$ and $-0.31$~mV.

The differential charge drawn at the reference ports differs by 16.3~aC. A 5.12-fF effective shunt reconciles the port and plate estimates if other paths cancel. Since the references also drive the DAC, the port currents cannot separate charge injection from clock feedthrough.

For a given drive $z=F_{0P}-F_{0N}$, the gate voltage follows directly from the charge on $C_0$. With $\delta$ denoting extended minus original timing, the differential gate-side charge $q_0$ satisfies
\begin{equation}
 q_0=C_0(a-z),\qquad
 \delta a=\delta z+\delta q_0/C_0 .\label{eq:q}
\end{equation}
At $0.35T$ of the first fine cycle, $\delta z=0.015~\uV$ and $\delta q_0=0.23245$~fC for $C_0=499.96$~fF. In (\ref{eq:q}) the charge term accounts for nearly the entire $464.95~\uV$ shift in $a$, while $Y$ changes by only $-0.031~\uV$.

\subsection{From Gate Charge to Residue Threshold}
Each floating gate couples to the opposite drain through an effective capacitance $C_p$. Let $p=P_P-P_N$ be the differential drain voltage and $C_\Sigma$ the total capacitance at one gate. For $\alpha=C_0/C_\Sigma$ and $K=C_p/C_\Sigma$, the normalized gate charge is $E=a-\alpha z+Kp$. The crossed drain indices give the positive sign of $Kp$. Two independent excursions yield $\alpha=0.9609$ and $K=0.00399$, or $C_\Sigma=520.3$~fF and $C_p=2.07$~fF (supplementary Section~\mbox{VI-B}).

Let $G$ denote the fitted differential preamplifier gain, so that $p_{\rm ss}=G a_{\rm ss}$. For $z=Y$, the settled gate voltage $a_\infty$ and its zero crossing $Y_*$ are
\begin{equation}
 a_\infty=\frac{\alpha Y+E}{1+KG},\qquad Y_*=-E/\alpha .\label{eq:threshold}
\end{equation}
With $G=35.19$, the slope is 0.843, yet $G$ cancels from the threshold. Just before sensing in \fig{handoff}, extending auto-zero changes $E$ from $-556.5$ to $-29.9~\uV$, giving thresholds of 579.13 and 31.10~\uV. Both reverse sign with $d_N$.

Using the initial $E$ and observed $Y$ in (\ref{eq:threshold}) predicts a gate shift of 461.79~\uV. Changes in $E$, plate tracking and drain settling account for the remaining 3.16~\uV{} (supplementary Section~\mbox{VII-C}).

The reset interval controls how much charge remains at the gates. With reset active after adder isolation, $E$ decays with a 25.2-ns time constant, halving every 17.4~ns. Once the gates float, $E$ stays nearly constant during the 93.0-ns drain recovery. Delaying the latch alone therefore cannot remove the offset.

\subsection{Impact on Conversion Accuracy}
The local dc fits in \fig{crossing} follow $a=gY+\beta d_N+c$, where $g$ is the slope, $\beta$ the decision coefficient and $c$ the constant offset. The threshold displacement $|\beta/g|$ falls from 581 to 31~\uV. The original value is nearly half a residue interval of $2R/1024\simeq1.17$~mV.

The charge model in (\ref{eq:threshold}) uses no dc threshold data. In a retrospective check it reproduced all 292 first decisions at 61 other dc settings using the recorded $Y$ and reversing $E$ for $d_N=+1$. Across the six pairs in supplementary Table~SIV, $|\delta a|$ ranged from 464.66 to 464.97~\uV{} while $|\delta Y|$ peaked at 0.204~\uV.

In 328 targeted dc pairs, the number of first fine decisions that disagreed with the residue sign fell from 38 to 2. All 36 changes crossed the carry between fine codes 511 and 512. Thus all ten bits reversed, yet the output shifted by only one code. Absolute error decreased in 32 pairs and was unchanged in the rest.

\smallfig{crossing}{\includegraphics[width=\columnwidth]{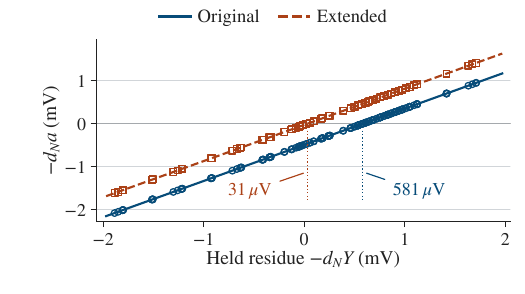}}{First fine comparison near zero residue. Multiplying both axes by $-d_N$ aligns the two polarities. Each line fits 164 observations within 2~mV of zero. Repeated observations may overlap.}

We define the terminal residue $t_{10}$ as the actual $Y$ sampled at $0.90T$ of trial ten. Since the last bit precedes the final transfer, $t_{10}$ can differ from the ideal $Rr_{10}$ without changing the code. In the dc tests the count with \mbox{$|t_{10}|>R/1024\simeq586~\uV$} fell from 21 to 1. A terminal excess alone determines neither code error nor SNDR.

The dc sweep favors small residues. With transient noise and a sinusoidal drive, only one of 116 paired conversions had an original residue within 2~mV of zero. Both timings gave identical codes in every pair.

\section{Converter Performance}
We simulated the ADC in Cadence Spectre APS with 130-nm CMOS transistor and metal--insulator--metal capacitor models. The wide and compact designs in \fig{spectrum} use fixed bias and ideal sensing resistors. The four-section design includes distributed polysilicon models for the sensing arms, compensation resistors and comparator loads.

\widefig{spectrum}{\includegraphics[width=1\textwidth]{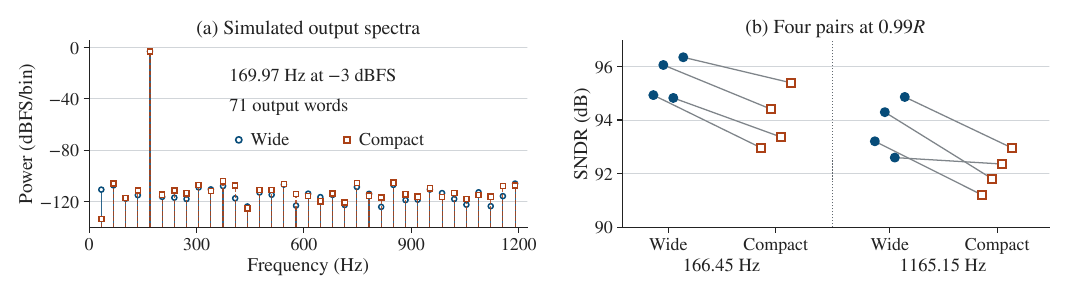}}{Transient-noise analysis with the original auto-zero timing. (a) Coherent spectra at normalized input frequency $f/f_o=5/71$ and $-3$~dBFS. Full-scale sine power is $R^2/2$. (b) Each line connects two 29-conversion records with the same input and noise seed. Four pairs were evaluated at each frequency.}
\begin{table*}[!t]
\centering
\caption{Performance of extended-counting ADCs}
\label{tab:comparison}
\footnotesize
\begin{tabular*}{\linewidth}{@{\extracolsep{\fill}}lccccccc@{}}
\toprule
&\multicolumn{3}{c}{Published measurements}&\multicolumn{1}{c}{Published simulation}&\multicolumn{3}{c}{This work}\\
\cmidrule(lr){2-4}\cmidrule(lr){5-5}\cmidrule(l){6-8}
& Mohamad~\cite{mohamad_1022-db_2020}& Kuo~\cite{kuo_multi-step_2021} & Guo~\cite{guo_946_2025} & Adin~\cite{adin_98-db_2025} & Wide & Compact & Polysilicon\\
\midrule
CMOS (nm) &180&180&180&180&130&130&130\\
Supply (V) &1.8&1.5&1.8&1.8&1.2&1.2&1.2\\
Rate (kS/s)&4.082&2.414&3.598&4.864&2.414&2.414&2.414\\
BW (kHz)&2.04&1.2&1.8&2.4&1.2&1.2&---\\
$f_{\rm in}$ (Hz)&347&170&374.9&1120&169.97&169.97&301.69\\
SNDR (dB)&95.5&96.6&94.6&98.0&93.80&92.03&---\\
ENOB (bits)&15.57&15.75&15.42&15.99&15.29&14.99&---\\
Power (\uW)&25.4&33.2&20.3&78.76&52.24&31.79&31.80\textsuperscript{a}\\
\bottomrule
\end{tabular*}\par
\smallskip
\begin{minipage}{.99\linewidth}\footnotesize
This work reports transistor-level simulations and net analog-port power. BW is the SNDR integration band. The wide and compact controls use ideal sensing resistors and 71 conversions with transient noise. \textsuperscript{a}Power for the ADC with four sections per arm is averaged over eight noiseless conversions. Dashes denote unavailable results. Published values follow the original definitions, including estimated off-chip calibration power for Guo. ENOB is $(\mathrm{SNDR}-1.76)/6.02$.
\end{minipage}
\end{table*}

\subsection{Conversion Rate and Signal Bandwidth}
One reset, 255 integrations and ten fine trials give a conversion time of $266T\simeq414~\us$ and an output rate $f_o\simeq2.414$~kS/s. Only the integration cycles contribute to the ideal rectangular aperture. Its magnitude at input frequency $f$ is
\begin{equation}
 |H(f)|=\left|\frac{\sin(\pi NfT)}{N\sin(\pi fT)}\right| .
\end{equation}
The response falls by 3~dB at 1.113~kHz and by 3.53~dB at the 1.2-kHz upper limit used for SNDR.

Each spectrum in \fig{spectrum}(a) uses 71 consecutive conversions from reset. At 33.99-Hz spacing, the 34 in-band bins used for noise and distortion include the harmonics. The transient-noise analysis spans 100~Hz to 500~MHz. The first two positive bins thus lie below the simulated noise band.

\subsection{Accuracy and Analog Energy per Conversion}
The wide OTA doubles the input transistor width and uses different bias and compensation. With 2.3~pF per output, its unchopped input-referred noise from 1~Hz to 1.2~kHz is 17.3~\uV{} rms, versus 24.7~\uV{} for the compact OTA.

At 170~Hz and $-3$~dBFS, the wide and compact designs in \fig{spectrum}(a) achieve 93.80 and 92.03~dB SNDR, respectively, with spurious-free dynamic ranges of 102.93 and 101.12~dBc. The compact design reduces net analog energy per conversion from 21.64 to 13.17~nJ (39.1\%) with a 1.77-dB SNDR penalty.

At $0.99R$ peak, the paired SNDR degradation in \fig{spectrum}(b) is $1.50\pm0.42$~dB at $f/f_o=2/29$ and $1.66\pm0.98$~dB at $14/29$ (mean $\pm$ sample standard deviation). The power in \tab{comparison} includes reset, local clock buffers and sign storage but excludes reference generation, clock synthesis and the digital backend.

\section{Conclusion}
At handoff the feedback capacitors must hold the residue while the comparator gates discharge. Extending auto-zero past adder isolation reduced the threshold displacement, although the paired tone codes remained unchanged. Sensing resistance and distributed capacitance must be designed jointly with CMFB compensation. Shorter arms with revised compensation restored stability but reduced gain and bandwidth. Only short noiseless transients were evaluated for the polysilicon ADC. Its SNDR with device noise and any system power benefit at equal accuracy remain unverified.

\bibliographystyle{IEEEtran}
\bibliography{references}
\end{document}